\documentclass[twocolumn,twocolappendix]{aastex701}

\newcommand{\Hunit}{km\,s$^{-1}$\,Mpc$^{-1}$}
\newcommand{\Ho}{$H_0$}

\shorttitle{A handful of supernovae and the Hubble tension}
\shortauthors{Melchiorri}

\begin{document}

\title{A Handful of Supernovae Cannot Close the Hubble Tension}

\author[0000-0001-5326-6003]{Alessandro Melchiorri}
\affiliation{Dipartimento di Fisica, Sapienza Universit\`a di Roma, P.le Aldo Moro 2, 00185 Roma, Italy}
\affiliation{INFN, Sezione di Roma, P.le Aldo Moro 2, 00185 Roma, Italy}
\email{alessandro.melchiorri@uniroma1.it}

\begin{abstract}
Can a few Type Ia supernova calibrators account for the gap between the local distance ladder and the Hubble constant from Planck in flat $\Lambda$CDM? At fixed Hubble-flow intercept, I refit the SH0ES Cepheid ladder after removing each of the 111,930 sets of four of its 42 calibrators, and four ladders calibrated with the tip of the red giant branch (TRGB). The lowest SH0ES value is 72.05~\Hunit, against 73.32 for all 42 and 67.4 for Planck: removing up to four closes at most 21\% of the gap, and the smallest remaining difference is 3.9$\sigma$. All 204 sets that lower \Ho\ by at least 1 contain SN~2007af. Exchanging Cepheid and TRGB distances on matched samples changes \Ho\ by at most 1.3 (0.04 for the largest). TRGB--supernova ladders are more sensitive to the calibrators chosen than to the distance indicator. The 25 supernovae that the H0DN compilation of 35 (TRGB-H0DN) shares with the analysis of Dhawan et al.\ give 70.53; the ten left out give 75.75, higher by $5.2\pm1.7$ (nominally 3.1$\sigma$), and by $5.4\pm1.7$ with the distances of Jang et al.\ where they exist. With those distances the 25 give 69.88 and all 35 give 71.6--72.7, depending on the calibration covariance; the remaining difference from the published 68.65 combines supernova analysis, Hubble-flow sample and two added calibrators. With its zero-point error, TRGB-H0DN lies 2.8$\sigma$ above Planck; smaller subsamples cannot decide between the two. The removal tests leave offsets common to all calibrators unconstrained.
\end{abstract}


\section{Introduction}

The local distance ladder gives a Hubble constant about five sigma above the value inferred from the cosmic microwave background in the standard cosmological model, $67.4\pm0.5$~\Hunit\ \citep{Riess2022, Brout2022, Planck2020}. Ladders calibrated with the tip of the red giant branch (TRGB) instead of Cepheids give values from 68.7 to 73 \citep{Freedman2019, Freedman2025, Anand2022, Scolnic2023, Li2025}. The lowest, $68.65\pm0.98$~(stat) $\pm1.21$~(sys, SN) $\pm1.2$~(sys, TRGB), comes from the analysis of \citet{Dhawan2026}, built on the new homogeneous TRGB distances of \citet{Jang2026}. In that analysis the new tip measurements, the value of \Ho\ and the direction of the shifts between variants were blinded. The identity of the calibrators was not, and distances and supernova magnitudes had already been published for 25 of the 27 \citep{Li2025}; the comparison of Section~3.3 between calibrators used and not used rests on those earlier values. Blinding does not by itself make a sample representative, a caveat that \citet{Dhawan2026} state for their own. Recent work attributes most of this spread to the choice of calibrating supernovae \citep{Li2025, H0DN2026}: the eleven TRGB calibrators that the Chicago--Carnegie Hubble Program (CCHP) did not use give 74.1 on their own \citep{Li2025}. For three of these eleven, \citet{Jang2026} find distances larger by 0.13--0.26~mag, which lowers the values they imply by 4--9, and \citet{Dhawan2026} find that, on the calibrators they share with SH0ES, most of the shift comes from which supernovae are included and not from the distance indicator.

Every ladder rests on a few dozen calibrators. If a handful of them could move \Ho\ by several units, the tension could be a matter of which supernovae were chosen. This Letter asks three questions. How far can four calibrators move each ladder? How much of the difference between ladders comes from the distances, and how much from the supernovae? And what, after that, is left of the tension?

\section{Five ladders on a common footing}

I compare five ladders (Table~\ref{tab:ladders}):
\begin{itemize}
\item \textit{SH0ES}: 42 SNe Ia (77 light curves) in 37 Cepheid hosts, with the distances, magnitudes $m_{B,\rm corr}$ and statistical plus systematic covariance of the Pantheon+SH0ES release \citep{Riess2022, Scolnic2022, Brout2022}, after its rows are paired again with those of the table where the two are in a different order (Appendix~\ref{app:est});
\item \textit{TRGB-H0DN}: the compilation of HST and JWST TRGB distances to the hosts of 35 SNe Ia, in 30 galaxies, tabulated by \citet{Li2025} and used by the H0DN Collaboration \citep{H0DN2026}, with the supernova magnitudes of the same table (Pantheon+, and those authors' fits for SN~2021J, 2020nvb and ASASSN-14lp). It is a compilation of the measurements available from several groups, not a separate set of distances: 24 of the 35 calibrators are those of the CCHP, with moduli that agree with those of \citet{Freedman2025} to 0.02~mag (rms), and \citet{Li2025} add new measurements for five hosts. The fits are those of this section, not the covariance treatment of the H0DN;
\item \textit{TRGB-F25}: 24 CCHP calibrators with the CCHP moduli \citep[the 25 supernovae of Table~3 of][without SN~2021pit]{Freedman2025} and the same magnitudes;
\item \textit{TRGB-J26}: the 29 TRGB-H0DN calibrators in hosts measured by \citet[Table~3]{Jang2026}, with their moduli and the same magnitudes; the zero-point error of 0.038~mag, common to all hosts, is removed from the per-host errors;
\item \textit{TRGB-D26}: the 27 calibrators of \citet{Dhawan2026}, in 23 hosts, with their own SALT2 fits and 153 Hubble-flow supernovae.
\end{itemize}

For the first four ladders the Hubble-flow intercept, $A=-3.5798\pm0.0091$ ($A=-5a_B$ in the notation of \citealt{Riess2022}), comes from the 277 Pantheon+ light curves of the 238 Hubble-flow supernovae used by SH0ES ($0.023<z<0.15$, $q_0=-0.55$, $j_0=1$). The calibrated magnitude $M_B$ is the generalized-least-squares mean of $m_{B,\rm corr}-\mu_{\rm host}$, with supernovae in the same host sharing its distance error, and $5\log_{10}H_0=M_B+25-A$; Appendix~\ref{app:est} gives the covariances and the removal procedure. Differences between these four ladders therefore come from the calibrators alone. The row ``TRGB-D26, P+'' of Table~\ref{tab:ladders} uses the same intercept and is not the fit of Dhawan et al.

The estimator reproduces the published values: with the covariance as released, 73.49 for SH0ES against $73.6\pm1.1$ from the joint flat-$\Lambda$CDM fit to the same data release \citep{Brout2022}, which becomes 73.32 once the rows are paired again; and, with the intercept of \citet{Li2025}, 72.3 for TRGB-H0DN against their 72.1. Errors include the supernova, host-distance and intercept terms, but not the TRGB zero point.

From the shifts of \Ho\ that Dhawan et al.\ give when each of their calibrators is removed (their Figure~9) I reconstruct the value implied by each calibrator, assuming equal weights (Appendix~\ref{app:rec}). Only TRGB-D26 depends on this.

\begin{deluxetable*}{lccccccc}
\tabletypesize{\footnotesize}
\tablewidth{0pt}
\tablecaption{The five ladders\label{tab:ladders}}
\tablehead{\colhead{Ladder} & \colhead{SNe} & \colhead{\Ho, this work} & \colhead{\Ho, published} & \colhead{$f_4$\tablenotemark{a}} & \colhead{$\Delta_4$\tablenotemark{b}} & \colhead{$\Delta_4$, one kept\tablenotemark{b}} & \colhead{To 67.4\tablenotemark{c}}}
\startdata
SH0ES (Cepheids) & 42 & $73.32\pm1.05$ & $73.04\pm1.04$\tablenotemark{d} & 0.18\% & 1.27 & 0.70 & $\leq33$ \\
TRGB-H0DN & 35 & $71.87\pm0.79$ & $72.1\pm1.1$ & 0.08\% & 1.19 & 0.85 & 22 \\
TRGB-F25 & 24 & $70.93\pm0.88$ & $70.39\pm1.22$\tablenotemark{e} & 3.6\% & 1.64 & 0.88 & 13 \\
TRGB-J26 & 29 & $70.12\pm0.84$ & \nodata & 0.14\% & 1.27 & 0.90 & 13 \\
TRGB-D26, P+ & 25 & $69.88\pm0.87$ & \nodata & 0.54\% & 1.47 & 1.01 & 9 \\
TRGB-D26, own fits & 27 & \nodata & $68.65\pm0.98$\tablenotemark{f} & \nodata & \nodata & \nodata & $\approx5$\tablenotemark{g} \\
\enddata
\tablecomments{\Ho\ and its shifts in \Hunit; shifts are computed before rounding. ``TRGB-D26, P+'': the 25 TRGB-D26 calibrators with magnitudes in the TRGB-H0DN table, with the Jang et al.\ moduli and the common intercept. The errors of the TRGB rows do not include the common zero point (0.038~mag, 1.2--1.3). The published value for TRGB-H0DN is that of \citet{Li2025}; its error is statistical, and their total is about 1.8.}
\tablenotetext{a}{Fraction of all sets of four calibrators whose removal lowers \Ho\ by at least 1.}
\tablenotetext{b}{Largest drop of \Ho\ from removing four calibrators; next column, the same among the sets that keep SN~2007af (first three rows) or SN~2011by (TRGB-J26 and TRGB-D26, P+).}
\tablenotetext{c}{Number of calibrators whose removal brings \Ho\ to 67.4 or below. For the TRGB ladders with Pantheon+ magnitudes it is the smallest such number. For SH0ES it is the number along the path that removes, at each step, the calibrator whose removal lowers \Ho\ most, an upper limit; the exhaustive search to five removals shows that at least six are needed.}
\tablenotetext{d}{\citet{Riess2022}, full Cepheid fit; \citet{Brout2022} give $73.6\pm1.1$ (flat $\Lambda$CDM) and $73.5\pm1.1$ (flat $w$CDM) from joint cosmological fits to the data release used here.}
\tablenotetext{e}{\citet{Freedman2025}, statistical only, with SNooPy fits made before version 2.7 and the CSP Hubble flow; with version 2.7 the same sample gives 72.05 \citep{H0DN2026}.}
\tablenotetext{f}{\citet{Dhawan2026}, statistical only; their systematic terms are 1.21 (SN) and 1.2 (TRGB).}
\tablenotetext{g}{Estimated from the equal-weight reconstruction of their leave-one-out shifts.}
\end{deluxetable*}

\section{Results}

\subsection{The most influential calibrators}
\begin{figure*}
\centering
\includegraphics[width=\textwidth]{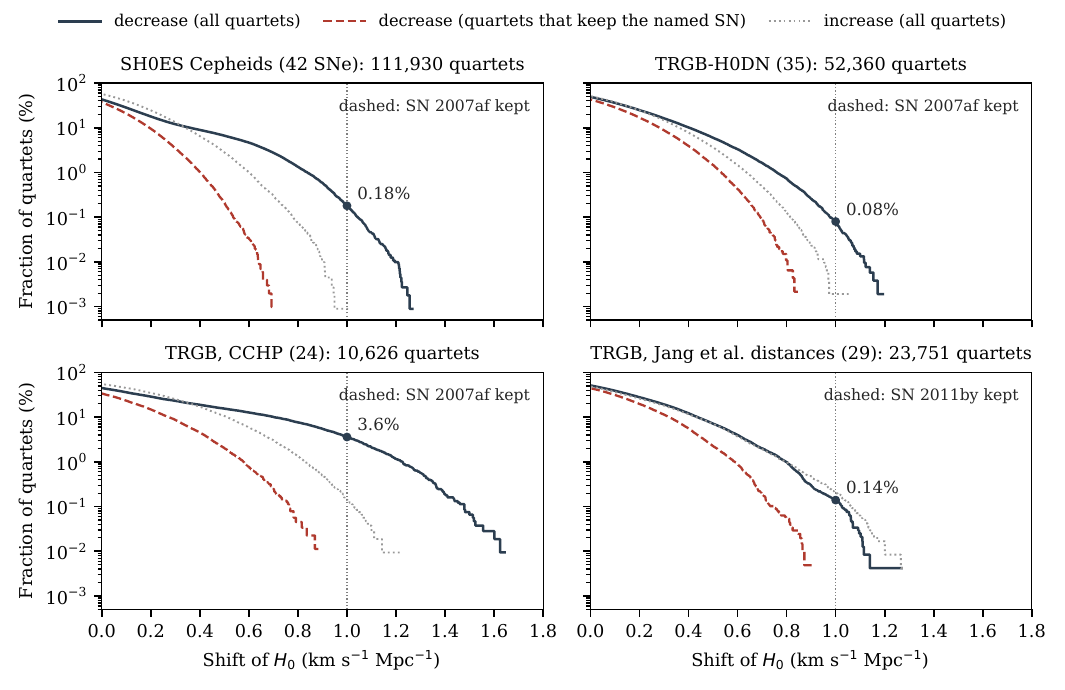}
\caption{Every set of four calibrators removed. Solid: the percentage of all sets (their number is in each panel title) whose removal lowers \Ho\ by at least the shift on the horizontal axis. Dotted: the percentage of all sets that raise \Ho\ by at least that shift. Dashed: among the sets that keep the named supernova (101,270, 46,376, 8,855 and 20,475 sets), the percentage that lower \Ho\ by at least that shift. Weights are recomputed after each removal; SH0ES uses its full covariance. Points mark the fraction at 1~\Hunit. The 25 TRGB-D26 calibrators with Pantheon+ magnitudes are not shown; their values are in Table~\ref{tab:ladders}.\label{fig:quartets}}
\end{figure*}

Removing every possible set of four calibrators (Figure~\ref{fig:quartets}; for SH0ES all 111,930 sets, refitted with the full covariance) shows how rare large shifts are. The sets that lower \Ho\ by at least 1~\Hunit\ are 0.18\% of all sets for SH0ES, 0.08\% for TRGB-H0DN and 3.6\% for TRGB-F25 (Table~\ref{tab:ladders}). In these three ladders every such set contains SN~2007af, in NGC~5584. Among the sets that keep it in the fit, no four calibrators lower SH0ES, TRGB-H0DN or TRGB-F25 by more than 0.70, 0.85 and 0.88. One set of four raises SH0ES by 1. Removing four whole host galaxies instead of four supernovae gives the same minimum: 164 of the 66,045 sets of four of the 37 hosts lower \Ho\ by 1, and the worst, NGC~5584, 3972, 3370 and 3254, are the hosts of the worst four supernovae. The choice of four is arbitrary, but the result does not depend on it: for SH0ES the largest drop from removing one, two, three, four or five calibrators, each found by exhaustive search, is 0.60, 0.85, 1.06, 1.27 and 1.47, about 0.2 for each calibrator after the first, and SN~2007af is in every one of these sets.

SN~2007af alone implies \Ho\ = 81--84, and its standardized residual against the other calibrators is $+3.4\sigma$ in SH0ES, $+2.8\sigma$ in TRGB-H0DN and $+3.2\sigma$ in TRGB-F25. Removing it lowers SH0ES, TRGB-H0DN and TRGB-F25 by 0.60, 0.44 and 0.77, more in absolute value than the most influential object does in 99.5\%, 95\% and 99.7\% of Gaussian mock samples of the three ladders. Nothing in its data marks it as faulty: its Cepheid and TRGB moduli agree, and Pantheon+ has four light-curve data sets for it \citep{Scolnic2022}, which share calibration terms. It has been singled out before. \citet{Hoyt2025} argued that it is an outlier, and \citet{Freedman2025} noted that it is the highest-weight calibrator of both the SH0ES and the CCHP samples and among the faintest, and that omitting it lowers the SH0ES value by 0.5--0.6 and their own from 70.39 to 69.96. The three ladders share its photometry, so this is one object, not three findings.

Influence is not the same as a large residual, and the other end of the distribution is populated too. In TRGB-H0DN, SN~2007on and SN~2021rhu lie on the side of SN~2007af, at $+2.0$ and $+2.2\sigma$, and SN~1981D lies at $-2.4\sigma$: it implies 56, but with 0.7\% of the weight its removal moves \Ho\ by 0.1. In the analysis of \citet[their Figure~9]{Dhawan2026} the three calibrators whose removal moves \Ho\ most all pull it down: SN~1991T ($+0.44$ when removed), SN~2021J ($+0.41$) and SN~1981D ($+0.21$). SN~1991T is the prototype of an overluminous subclass, which they keep in their fiducial sample; without the 1991T-like objects they find 68.83. Neither tail is a reason to drop objects after the fact. The removal test measures how far each ladder depends on them.

The ladders without SN~2007af have a most influential object of their own. In TRGB-J26 all 33 sets that reach one unit contain SN~2011by, and the sets that keep it lower \Ho\ by 0.90 at most; among the 25 calibrators shared with Dhawan et al., 66 of the 68 such sets contain it. Here the influence comes from the distances and their weights: for the same 29 supernovae and magnitudes, those of TRGB-H0DN give no set above one unit (Appendix~\ref{app:2011by}). Removing SN~2011by alone lowers TRGB-J26 by 0.41, which the most influential object exceeds in 28\% of Gaussian mocks: a supernova can be in every extreme set and be ordinary on its own.

Beyond these objects, the ladders behave as Gaussian scatter of about 0.15~mag per calibrator predicts for effective sample sizes ($1/\sum w_i^2$, with one weight per supernova) of 20--31. For SH0ES the covariance covers the scatter of the calibrators ($\chi^2=56$ for 76 degrees of freedom); for TRGB-H0DN the quoted errors give $\chi^2=47$ for 34 ($p=0.06$), and 37 for 33 once the two groups of Section~3.3 have separate means.
 None of 23 splits by population survives a Holm correction (Appendix~\ref{app:est}), but only differences above about 0.2~mag could have been detected.

\subsection{Same supernovae: distances and fits}
Where Cepheid and TRGB distances exist for the same hosts, their mean offsets are small (Table~\ref{tab:controls}, Figure~\ref{fig:two}). The CCHP moduli exceed the SH0ES moduli of 15 hosts by $0.024\pm0.020$~mag \citep[Table~3]{Freedman2025}, and the Jang et al.\ moduli exceed those of 15 hosts by $0.04\pm0.02$~mag, or 0.03 unweighted \citep{Jang2026}: at a nominal 95\% confidence, which neglects the anchors the hosts share, the offset is below 4\% in distance. With the supernovae and weights fixed, replacing TRGB with Cepheid distances changes \Ho\ by $+0.97$ for the 16 CCHP calibrators that have both (15 hosts, TRGB weights), by 0.00 for the 22 of TRGB-H0DN (20 hosts) with the TRGB-H0DN magnitudes and weights and $-0.04$ with those of SH0ES, by $+1.12$ for the 17 SH0ES calibrators in Jang et al.\ hosts (15 hosts, SH0ES weights), and $+0.59$ in Dhawan et al.'s own refit of the 16 calibrators they share with SH0ES \citep[Table~9]{Dhawan2026}. The result depends on the Cepheid moduli adopted: the first uses those of \citet{Riess2022} as tabulated by \citet{Freedman2025}, the second and third those of the Pantheon+SH0ES release, with which the first becomes $+1.32$.

On samples of this size the supernova analysis matters about as much, and its sign is not fixed. For the 16 SH0ES calibrators with Cepheid distances and the same Hubble flow, the Pantheon+ standardized magnitudes and covariance give 0.60 more than the SALT2 analysis of Dhawan et al.\ (72.05 against 71.45); for 20 calibrators and 147 Hubble-flow supernovae in both catalogues, 0.97 more. With the Pantheon+ light-curve parameters in their own pipeline \Ho\ falls instead, by 0.74 and 1.07 \citep{Dhawan2026}: the two Pantheon+ products differ by 1.3 and 2.0, and the sign of the net comparison is set by the steps that follow the light-curve fit. For the 24 CCHP calibrators, \citet[Table~C.1]{H0DN2026} find 71.0--71.1 with Pantheon+, SALT3 and BayeSN, and with SNooPy 70.31 before version 2.7, as in \citet{Freedman2025}, and 72.05 after it. These comparisons share low-redshift photometry and are not independent, and the largest shifts involve an update of a fitter or different cuts. With all 55 calibrators (52 for BayeSN) the same four fitters span 0.2; with the 42 of SH0ES they span 1.2 on all distances and 1.6 on the Cepheid distances alone, BayeSN being the highest \citep[Table~C.1]{H0DN2026}. The spread is smallest for the largest sample, although the samples differ in more than size.

\subsection{From 71.9 to 68.65}
\begin{figure*}
\centering
\includegraphics[width=\textwidth]{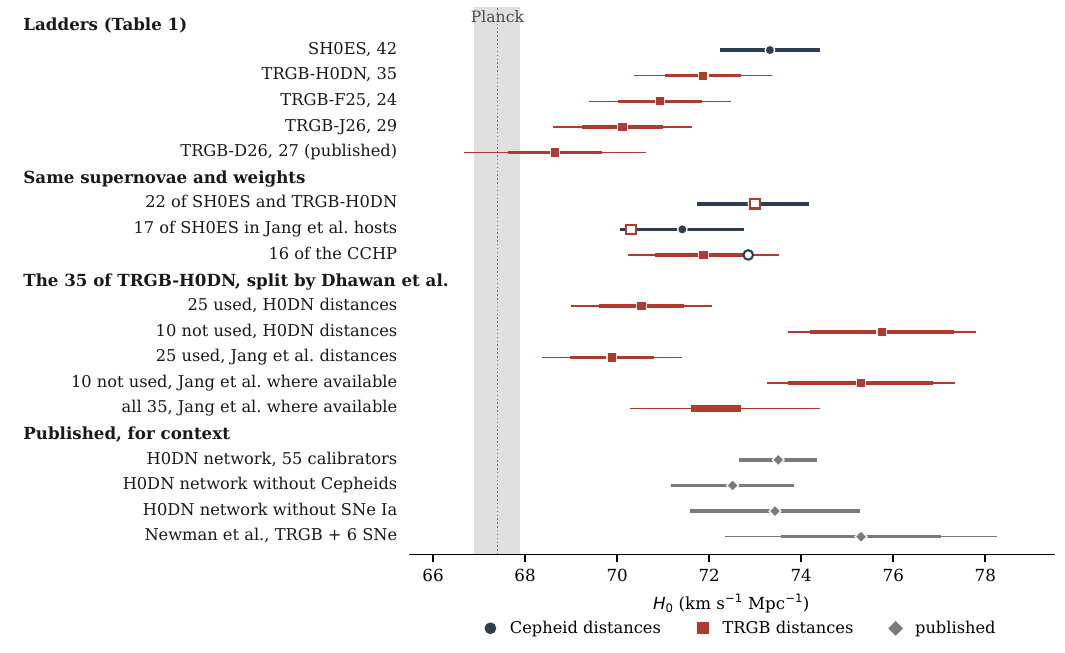}
\caption{The ladders of Table~\ref{tab:ladders} and the comparisons of Table~\ref{tab:controls}. Thick bars are the errors of Section~2; thin bars add the TRGB zero point of 0.038~mag or, for published values, the quoted systematic errors. Open symbols: the same supernovae and weights with the other distance indicator. For all 35 calibrators with the Jang et al.\ distances the thick bar is the range of central values over the calibration covariances of Appendix~\ref{app:mixed}, and the thin bar the envelope of their errors. Grey: published values, not recomputed here \citep{H0DN2026, Newman2026}. The band is $67.4\pm0.5$ \citep{Planck2020}.\label{fig:two}}
\end{figure*}

TRGB-H0DN and the sample of Dhawan et al.\ share 25 calibrators. The 3.2~\Hunit\ between TRGB-H0DN on the common intercept (71.87; the published value is 72.1) and the Dhawan et al.\ value splits into three steps. They follow one order of changes and are not independent contributions; Table~\ref{tab:controls} and Figure~\ref{fig:two} show the samples on both sides of each.

\begin{deluxetable}{llcc}
\tabletypesize{\footnotesize}
\tablewidth{0pt}
\tablecaption{Controlled comparisons\label{tab:controls}}
\tablehead{\colhead{Sample} & \colhead{Distances} & \colhead{SNe} & \colhead{\Ho}}
\startdata
\multicolumn{4}{l}{\textit{Same supernovae and weights}} \\
SH0ES and TRGB-H0DN & Cepheid & 22 & $72.95\pm1.19$ \\
 & TRGB, H0DN & 22 & 72.99 \\
SH0ES in Jang et al.\ hosts & Cepheid & 17 & $71.42\pm1.31$ \\
 & TRGB, Jang et al. & 17 & 70.30 \\
CCHP & TRGB, CCHP & 16 & $71.88\pm1.03$ \\
 & Cepheid & 16 & 72.85 \\
\multicolumn{4}{l}{\textit{The 35 of TRGB-H0DN, split by Dhawan et al.}} \\
Used & TRGB, H0DN & 25 & $70.53\pm0.89$ \\
Not used & TRGB, H0DN & 10 & $75.75\pm1.52$ \\
Used & TRGB, Jang et al. & 25 & $69.88\pm0.87$ \\
Not used & TRGB, Jang et al.\tablenotemark{a} & 10 & $75.30\pm1.54$ \\
All & TRGB, Jang et al.\tablenotemark{a} & 35 & 71.6--72.7\tablenotemark{b} \\
\multicolumn{4}{l}{\textit{Published, not recomputed here}} \\
H0DN network, all & several & 55 & $73.50\pm0.81$ \\
H0DN network, no Cepheids & several & \nodata & $72.51\pm1.30$ \\
H0DN network, no SNe Ia & TRGB, SBF, masers & 0 & $73.43\pm1.80$ \\
Newman et al. & TRGB & 6 & $75.3\pm1.7\pm2.4$ \\
\enddata
\tablecomments{\Ho\ in \Hunit. First block: the first row of each pair is the fit, with the SH0ES magnitudes and covariance for the first two pairs and the TRGB-H0DN magnitudes for the third; the second row replaces the distances at fixed supernovae and weights. With the TRGB-H0DN magnitudes and weights the first pair differs by 0.00 (Section~3.2). Errors of the TRGB rows of this work are statistical and do not include the zero point; this holds for the ten not used with the Jang et al.\ distances, while the row for all 35 spans separate zero points for the two sets of distances. Published values: the network fits V00, V08 and O2 of \citet{H0DN2026}, and \citet{Newman2026}.}
\tablenotetext{a}{Jang et al.\ distances where they exist, TRGB-H0DN distances for the six other hosts.}
\tablenotetext{b}{Range over the calibration covariances of Appendix~\ref{app:mixed}; errors of 1.3--1.7.}
\end{deluxetable}

\begin{itemize}
\item \textit{Which supernovae: $-1.33\pm0.44$.} The ten TRGB-H0DN calibrators that Dhawan et al.\ do not use give $75.8\pm1.5$, which is $5.2\pm1.7$ above the 25 they share (3.1$\sigma$ with the quoted errors, which describe the scatter within each group). With the Jang et al.\ distances where they exist the two groups give 69.9 and $75.3\pm1.5$, a difference of $5.4\pm1.7$. Six are in hosts without a Jang et al.\ distance, which account for $-1.03$ of the step, SN~2007af alone for $-0.53$; four (SN~1989B, 1998bu, 2007on and 2007sr) fail their cuts, for $-0.30$ (each averaged over the two orders of removal). The sign of this difference is stable and its size is not. After the removal of any four of the 35, the remaining members of the ten still give the higher value, and the difference stays above 2$\sigma$ for 96.9\% of the sets; but it falls to $4.0\pm1.8$ without SN~2007af and to $1.7\pm2.1$ (0.8$\sigma$) without SN~2007af, 2018gv, 2007on and 2012ht, all four among the ten and 40\% of that group. Only 0.6\% of all ways of removing ten of the 35 calibrators, drawn uniformly, lower \Ho\ as much. Conditional draws give 0.8\% to 10\% (Appendix~\ref{app:sel}): 7\% when six single-supernova hosts are drawn with the distances of the six that lack a Jang et al.\ distance, five of which lie at 20--30~Mpc; the sample of Jang et al.\ is limited to hosts with HST/ACS imaging. These frequencies describe how the selection was made; they are not evidence of an effect of distance. A linear trend of calibrated magnitude with distance modulus is not detected, with slopes of $+0.04\pm0.03$~mag per mag in TRGB-H0DN and $+0.02\pm0.02$ in SH0ES, and nothing indicates which of the two groups would better represent the Hubble flow. A trend has been claimed \citep{Freedman2025} and disputed \citep{Riess2022, Li2025}.
Within SH0ES the same pattern appears with one Hubble flow: the 16 calibrators shared with Dhawan et al.\ give $71.25\pm1.33$ and the other 26 give $75.10\pm1.27$, a difference of $3.9\pm1.5$ (2.5$\sigma$; the covariance correlates the two means at 0.28), and 1.8\% of random sets of 16 of the 42 are as low. With their own selections, \citet{Dhawan2026} find 72.05 for 16 calibrators and 57 Hubble-flow supernovae, and 74.33 for the 25 calibrators and 181 Hubble-flow supernovae outside their sample.
\item \textit{Distances: $-0.65$.} The Jang et al.\ moduli for the same 25 supernovae give 69.88: $-0.91$ from the moduli, mostly from NGC~3982, NGC~1365 and NGC~4414, and $+0.26$ from the new weights (averaged over the two orders of substitution). For NGC~3982 and NGC~4414 the new moduli are 0.26 and 0.21~mag above those of TRGB-H0DN \citep{Jang2026}.
\item \textit{Supernova analysis, Hubble flow and two added calibrators: $-1.23$.} The remaining difference combines changes in standardization, covariance and Hubble-flow selection with the addition of SN~1991T and SN~2020nlb, which are not in the public catalogues. On 20 shared calibrators, Dhawan et al.\ find 0.97 between the two analyses. Separating the effect of the two added supernovae would require a matched refit of the 25 shared calibrators; the equal-weight reconstruction gives an illustrative split only (Appendix~\ref{app:rec}).
\end{itemize}
\section{Where the tension stands}

The answer to the opening question has three parts.

\textit{The Cepheid gap does not come from a handful of calibrators.} SH0ES lies 5.9~\Hunit\ above 67.4. The worst four calibrators (SN~1994ae, 2007af, 2011by and 2019np), found by exhaustive search, lower \Ho\ to 72.05 and close 1.27 of it, or 21\%; the ladder is then 3.9$\sigma$ above $67.4\pm0.5$, against 5.1$\sigma$ with all 42. No removal of up to four calibrators leaves a smaller difference: over all such sets, the smallest distance from 67.4 in units of the refitted error is 3.87$\sigma$ (Appendix~\ref{app:est}). Removing at each step the calibrator whose removal lowers \Ho\ most, eight close 2.1 and it takes 33 of the 42 to reach 67.4. What would close the gap is a coherent shift of 0.18~mag in all calibrator distance moduli, at fixed supernova magnitudes and intercept, or an equivalent difference between calibrators and Hubble flow; after the four removals that minimize \Ho, 0.14~mag is still needed. Splitting the Hubble flow at a host mass of $10^{10}\,M_\odot$ gives 73.2 and 73.5, about 0.2 on either side of the full value. These tests cannot see effects common to all calibrators, such as the anchors or zero points, on which the five-sigma significance of the tension \citep{Riess2022} also rests. Testing such an offset requires an independent check of the relative scale of calibrator and Hubble-flow supernovae.

\textit{The lower TRGB values are not evidence against the Cepheid distances.} Where the two indicators meet, their mean offsets correspond to 1--2\% in distance. The TRGB ladders are lower because they use other supernovae, in two cases distances longer by 1--2\%, and, in TRGB-D26, another supernova analysis. Changing the supernova analysis moves the Cepheid ladder by between $-0.6$ \citep{Dhawan2026} and $+1.5$ \citep[BayeSN against Pantheon+ on the Cepheid distances;][]{H0DN2026}: downward, a tenth of its gap.

\textit{No TRGB--supernova subsample decides on its own.} The TRGB--supernova ladders of Table~\ref{tab:ladders} span 68.65 to 71.9, and the spread follows the calibrators used; other routes through the TRGB give higher values (Table~\ref{tab:controls}). The 29 with homogeneous distances and Pantheon+ magnitudes give $70.1\pm0.8$, plus 1.2 from the zero point: between 67.4 and SH0ES, 1.7$\sigma$ from the first and 13 removals away from it. The ladder of Dhawan et al.\ lies 1.25 above 67.4, within its own errors \citep[0.6$\sigma$;][]{Dhawan2026}, and, in the equal-weight reconstruction, about five removals bring it there; beyond the 1.7$\sigma$ of its distances, its closeness to the early universe comes from its cuts, its supernova analysis and the two calibrators it adds. The restriction to hosts with the new distances is itself a choice of calibrators: the six left out raise \Ho\ by 1.0 (Section~3.3). Keeping them with their earlier distances, next to the new distances for the others, does not settle the matter: the 35 then give between 71.6 and 72.7, depending on the calibration covariance assumed between the two sets of distances, which fixes the weight of the six (Appendix~\ref{app:mixed}). All 35 TRGB calibrators give $71.9\pm0.8$. Three estimates of their distance from 67.4, which differ in central value as well as in systematic budget, are 2.8$\sigma$ with the zero-point error of 0.038~mag adopted above, 2.5$\sigma$ with the value and total error published by \citet{Li2025} ($72.1\pm1.8$), and 3.1$\sigma$ for the same sample in the network fit of the H0DN ($72.2\pm1.5$). Without Type~Ia supernovae, the H0DN route through the TRGB, surface-brightness fluctuations and masers gives $73.4\pm1.8$, 3.2$\sigma$ above 67.4, and their network without Cepheids $72.5\pm1.3$ \citep[Table~\ref{tab:controls};][]{H0DN2026}. A further TRGB--supernova ladder, built on six fast-declining supernovae in five early-type hosts, four of them among the hosts of the 35, gives $75.3\pm1.7$~(stat) $\pm2.4$~(sys) \citep{Newman2026}. These values share the TRGB zero point, and in part the supernovae, and are not independent. The estimates that use all the TRGB calibrators, with or without supernovae, lie 2.5--3.2$\sigma$ above 67.4; the small subsamples studied here cannot decide. If the difference between the calibrators used and those left out is a fluctuation, the larger sample is the better estimate. If it is not, its cause has to be found before either group is preferred: nothing at present says which of the two it would affect. Dhawan et al.\ themselves conclude that any supernova ladder is limited by the small number of calibrators and by how well they represent the Hubble flow.

As a design figure, a supernova ladder that is stable against the choice of calibrators needs about 70 of them: with equal weights and a Gaussian scatter of 0.15~mag, the shift from removing any four then stays below 1\% in both directions in nine samples out of ten (86 are needed for 0.18~mag; Appendix~\ref{app:est}). The ladders studied here have 24--42, with effective sample sizes of 20--30. The 55 calibrators that the H0DN Collaboration combine from both indicators come closer to that number than any single ladder. A decisive TRGB--supernova ladder would also need homogeneous distances, selection rules fixed in advance, hosts matched to the Hubble flow, one light-curve fitter for calibrators and flow, and per-object tables. The first checks are concrete: a homogeneous TRGB distance to NGC~5584; the distances to NGC~3982, NGC~4414 and NGC~4457, which differ by 0.13--0.26~mag between analyses \citep{Jang2026}; and the photometry of SN~2021J.

\textit{Caveats.} Four of the five ladders use one fitter, Pantheon+ SALT2, and cannot see the shifts that other fitters give on small samples. Cepheid covariance enters only the SH0ES ladder. The 68.65 of Dhawan et al.\ is their published value; the magnitudes of their individual calibrators and the number of removals quoted for their ladder come from a reconstruction that may be worse than 0.1~mag per object for an analysis that refits its standardization after each removal. The counts of sets of four are frequencies in the observed catalogues, not probabilities for future samples; the number of removals was chosen after looking at the data, and the mocks assume Gaussian scatter.

\begin{acknowledgments}
I thank Asantha Cooray for pointing out that the rows of the released Pantheon+SH0ES covariance are not always in the order of the table, and the SH0ES, Pantheon+, CCHP, H0DN, Li et al., Jang et al.\ and Dhawan et al.\ teams for making their data and results public.

\textit{Use of AI tools.} A large language model (Claude, Anthropic) was used, under my supervision, to write and run the Python scripts that recompute the fits, the removal tests and the control calculations of this Letter from the public tables, to draw the three figures from those calculations, to check the reference list against the published records, and to draft and edit parts of the text. AI tools are not authors. I have checked the results, the figures, the text and the references, and I take full responsibility for them. The scripts, and the tables they read, are available from the author on request.
\end{acknowledgments}

\software{NumPy \citep{Harris2020}, SciPy \citep{Virtanen2020}, pandas \citep{McKinney2010}, Matplotlib \citep{Hunter2007}}

\appendix

\section{Estimator, removal statistics and mocks}\phantomsection\label{app:est}
For calibrator rows with $y_i=m_{B,{\rm corr},i}-\mu_i$ and covariance $V$, the weights are $w=V^{-1}\mathbf{1}/(\mathbf{1}^{T}V^{-1}\mathbf{1})$ and $M_B=w^{T}y$. For SH0ES, $V$ is the block of the Pantheon+SH0ES covariance for the 77 light curves of the 42 calibrators, in which the Cepheid distance covariance is already added to that of the supernovae \citep{Brout2022}; one fitted mean leaves the 76 degrees of freedom of Section~3.1. For the TRGB ladders, $V_{ij}=\sigma_{m,i}^2\delta_{ij}+\sigma_{\mu,h}^2$ when supernovae $i$ and $j$ are in the same host $h$. The variance of $5\log_{10}H_0$ is $w^{T}Vw+{\rm Var}(A)-2\,w^{T}{\rm Cov}(y,A)$, and I set the last term to zero. The per-host errors of TRGB-H0DN and of the CCHP are used as tabulated, without separating the terms they may share through NGC~4258. In the release covariance the correlation between $M_B$ and $A$ is 0.03; including it changes the SH0ES error from 1.045 to 1.037 and the significances below by 0.03 at most.

The rows of the released covariance are not in the order of the released table wherever several rows share a redshift $z_{\rm HD}$ (A.~Cooray 2026, private communication). I identify the calibrator rows of the matrix from their covariances with the other calibrators, which follow the Cepheid host covariance of the SH0ES linear system released by \citet{Riess2022}, and from the supernova block of that system. Five groups are affected. The two rows at the positions of SN~2012fr belong to non-calibrators at the same redshift (errors of 0.40~mag and no Cepheid covariance), while its own rows, with errors of 0.17 and 0.12~mag, are at the positions of SN~1992A and SN~2007on. The rows of SN~2011by and SN~1998aq, which are in different hosts, are exchanged. The light curves of SN~2009ig, SN~2002dp and SN~2018gv are permuted among themselves; for SN~2018gv the pairing is the least certain, and the alternatives change \Ho\ by 0.03 at most. In addition, between different supernovae in one host (NGC~1448, 3147, 5468 and 5643) the statistical matrix carries twice the Cepheid variance of the host, and I remove it once. With the covariance as released the estimator gives $73.49\pm1.06$ and $\chi^2=57.1$; SN~2012fr has 1\% of the weight instead of 5\%; 215 sets of four lower \Ho\ by 1, all with SN~2007af; the worst four (SN~2007af, 2011by, 2012ht and 2019np) give 72.14 and the minimum of $Z$ defined below is 3.88. A covariance built directly from the supernova block and the Cepheid host covariance of the SH0ES system gives the same weights as the corrected matrix for SN~2012fr, SN~2011by and SN~2007af (5\%, 3\% and 6\%) and \Ho\ of 73.3--73.4. Of the 277 Hubble-flow rows, 97 are in groups of equal redshift and cannot be checked in this way; random orders inside those groups move $A$ by 0.001 (rms), or 0.04~\Hunit.

For a removed set $S$, all rows of its supernovae are deleted, the weights are recomputed from the retained block of $V$, and $H(S)$ is the refitted value with error $\sigma(S)$. Then $\Delta_k=H(\emptyset)-\min_{|S|=k}H(S)$, $f_k$ is the fraction of the sets with $|S|=k$ for which $H(\emptyset)-H(S)\geq1$~\Hunit, and
\begin{equation}
Z(S)=\frac{H(S)-67.4}{\sqrt{\sigma^2(S)+0.5^2}} .
\end{equation}
For SH0ES the minimum of $Z$ over all sets of zero, one, two, three and four supernovae is 5.11, 4.56, 4.31, 4.07 and 3.87. Up to three removals it is reached by the set that minimizes $H$: SN~2007af, to which SN~2019np and SN~1994ae are added in turn. With four, $H$ is lowest when SN~2011by is added (72.05, with $Z=3.88$) and $Z$ is lowest when SN~2012ht is added instead. The refitted error grows from 1.05 to 1.09. These are nominal Gaussian values for fixed sets. Taken as a test of the composite hypothesis that some removal of up to four calibrators leaves a ladder consistent with 67.4, the largest of the $p$-values over the sets, the one at the minimum of $Z$, is the valid one \citep[an intersection--union test;][]{Berger1996}, $5.5\times10^{-5}$ for $Z=3.87$; it requires calibrated errors for each fixed set, and the number of removals was not fixed in advance.

In $10^5$ Gaussian mocks drawn from $V$, the largest absolute shift from removing one supernova reaches the observed one in 0.5\% of cases for SH0ES, 5\% for TRGB-H0DN, 0.3\% for TRGB-F25, 28\% for TRGB-J26 and 23\% for TRGB-D26, P+. For the number of calibrators quoted in Section~4, $2\times10^5$ samples with equal weights and Gaussian scatter $\sigma$ keep every set of four below 1\% in both directions in about 90\% of cases for $N=70$ and $\sigma=0.15$~mag, in about 36\% for $N=70$ and 0.18~mag, and in about 90\% for $N=86$ and 0.18~mag; for $N=42$ and 55 with 0.15~mag the fractions are about 2\% and 30\%. The effective number of calibrators does not by itself fix the influence of the four most extreme objects.

The standardized residual of a calibrator is its offset from the mean of the others in units of the combined error; the Chauvenet limit is 2.5$\sigma$ for 42 objects and 2.3$\sigma$ for 24. The trend with distance of Section~3.3 is the slope $b$ of $m_{B,\rm corr}-\mu$ against $\mu$. The error of $\mu$ enters both axes with opposite signs, so for the TRGB ladders the slope is fitted with residual covariance $V_{\rm SN}+(1+b)^2V_\mu$: $+0.043$ with a $\Delta\chi^2=1$ interval of $[+0.010,+0.076]$ for TRGB-H0DN (1.3$\sigma$ from zero) and $+0.009$ $[-0.026,+0.045]$ for TRGB-J26. For SH0ES, whose release covariance does not separate the two terms, the generalized-least-squares slope is $+0.017\pm0.024$. These are descriptive checks on the observed samples.

The 23 splits by population are by host type and mass, discovery era, subtype, light-curve stretch and colour, siblings, and membership of other samples. After a Holm correction \citep{Holm1979} the smallest adjusted $p$ is 0.52.

\section{Selection counts}\phantomsection\label{app:sel}
The counts of Section~3.3 are the numbers of subsets of the TRGB-H0DN calibrators whose removal gives \Ho\ at or below that of the 25 shared calibrators (70.53), with the TRGB-H0DN distances. Ten removals drawn uniformly among the 35: 1,050,747 of 183,579,396 (0.57\%). The six missing hosts fixed and four removals among the other 29: 2,284 of 23,751 (9.6\%). The four cuts fixed and six removals among the other 31: 5,977 of 736,281 (0.81\%). The four cuts fixed and six hosts drawn among those left with one supernova, one of the 12 within 20~Mpc and five of the 11 at 20--30~Mpc: 375 of 5,544 (6.8\%). The one such host beyond 30~Mpc is not drawn. Distances are from the TRGB-H0DN moduli.

The contrast between the ten calibrators not used and the 25 shared is recomputed after removing every set of $k$ of the 35, keeping the group labels. Its smallest value is $5.22\pm1.71$, $4.02\pm1.80$, $3.14\pm1.92$, $2.32\pm1.96$ and $1.74\pm2.11$ for $k=0$ to 4, reached by removing SN~2007af, then SN~2018gv, SN~2007on and SN~2012ht in turn; the smallest ratio to the error is reached by the same sets. The difference is positive for all sets and at least twice its error for all 35 single removals, 593 of 595 pairs, 6,445 of 6,545 triplets and 50,729 of 52,360 sets of four. The errors use the linear propagation of the two generalized-least-squares means with the covariance of Appendix~\ref{app:est}, which includes the distance of NGC~1404 shared by SN~2007on and SN~2011iv across the two groups.

\section{SN~2011by at fixed composition}\phantomsection\label{app:2011by}
The removal of all sets of four is repeated here for the same supernovae, magnitudes and intercept, with the distances and weights of TRGB-H0DN and of Jang et al. For the 29 calibrators in Jang et al.\ hosts (23,751 sets), those of TRGB-H0DN give 70.91, no set that lowers \Ho\ by 1 and a largest drop of 0.94 (0.86 among the sets that keep SN~2011by); those of Jang et al.\ give 70.12, 33 such sets, all with SN~2011by, and a largest drop of 1.27 (0.90). For the 25 shared with Dhawan et al.\ (12,650 sets) the same numbers are 70.53, 6 sets, all with it, and 1.09 (0.95) for TRGB-H0DN, and 69.88, 68 sets, 66 with it, and 1.47 (1.01) for Jang et al. The set with the largest drop in TRGB-J26 is SN~2021rhu, 2011by, 1994ae and 2001el.

\section{The reconstruction of TRGB-D26}\phantomsection\label{app:rec}
The 27 leave-one-out shifts are read from Figure~9 of Dhawan et al., where they are printed to 0.01. For an equal-weight mean of $N$ magnitudes with fixed standardization, the leave-one-out values $H_0^{(-i)}$ give the offset of each calibrator from the mean, $M_i-\bar M=-(N-1)\,5\log_{10}[H_0^{(-i)}/H_0]$; with unequal fixed weights $w_i$, $N-1$ becomes $(1-w_i)/w_i$. This is not an inversion of their joint fit. For equal weights and fixed standardization $\sum_i\ln[H_0^{(-i)}/H_0]=0$, while the 27 published values give 0.003 (their shifts sum to $+0.21$): the description is not exact, whether because of unequal weights, of parameters refitted after each removal, or of the use of medians. Applied to the ladders of Table~\ref{tab:ladders}, for which the true offsets are known, the equal-weight formula has an rms error of 0.10--0.12~mag per object and errors of up to 0.4~mag for the calibrators of lowest weight.

\begin{figure}
\centering
\includegraphics[width=\columnwidth]{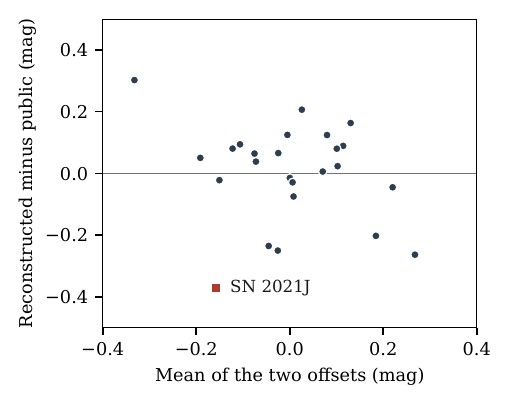}
\caption{The 25 supernovae shared by TRGB-H0DN and TRGB-D26: offset reconstructed from the leave-one-out shifts of Dhawan et al.\ minus the offset from the TRGB-H0DN magnitudes, against the mean of the two (magnitudes relative to the sample mean, both with the Jang et al.\ moduli; negative means a brighter calibrator and a lower \Ho\ in the reconstruction). The vertical axis rests on the equal-weight reconstruction.\label{fig:paired}}
\end{figure}

In the reconstruction, the last step of Section~3.3 splits into $-0.75$ from their light-curve fits and Hubble flow, for the 25 shared calibrators, and $-0.48$ from SN~1991T and SN~2020nlb, the sum of their two shifts (0.50 for their joint removal with equal weights); the split is illustrative. For the 25 shared supernovae the reconstructed offsets and those from the public magnitudes differ with an rms of 0.16~mag and correlate at $r=0.5$ (0.14~mag and 0.6 without SN~2021J; Figure~\ref{fig:paired}). Both use the Jang et al.\ moduli, so the correlation alone does not measure the agreement between the two supernova analyses. The largest single difference is SN~2021J: with the Jang et al.\ distance and the TRGB-H0DN magnitude it implies 70.3 \citep[70.6 with the Hubble flow of Li et al.\ in][Table~5]{Jang2026}, in the reconstruction from 59, for equal weights, to 64, for twice the mean weight. Neither is a value published by Dhawan et al.; one would need standardized residuals in a common convention.

\section{Mixed calibrations}\phantomsection\label{app:mixed}
If the six hosts without a Jang et al.\ distance are kept with their TRGB-H0DN distances, next to the Jang et al.\ distances for the other 29 calibrators, the combined value depends on the calibration covariance between the two sets. Five of the six hosts have JWST distances calibrated through NGC~4258 \citep{Li2025}, largely independent of the HST zero point of Jang et al. The covariance of the two zero points is an assumption. If the two calibrations share only the maser distance (0.038~mag for the Jang et al.\ zero point, an assumed 0.045--0.055~mag for the six, and a covariance of 0.20 times the maser variance of $0.032^2$~mag$^2$, 0.20 being the inverse-variance weight of NGC~4258 among the four anchors of Jang et al.) they give 71.6--71.9, with an error of 1.3, and the six carry 25--29\%. With independent zero points of 0.038~mag they give $72.1\pm1.3$ (33\%). If the zero point of Jang et al.\ is restricted to NGC~4258 (0.056~mag, with the maser distance fully shared) they give $72.7\pm1.7$ with 0.045~mag for the six, which then carry 42\%, and $72.3\pm1.8$ with 0.055~mag (36\%). In these cases the ten calibrators not used by Dhawan et al.\ lie 2.4--2.6$\sigma$ above the 25. In the limit of one zero point common to all hosts, which does not describe two separate calibrations, the 35 give 71.2 with a statistical error of 0.8, the six carry 18\% of the weight and the difference is 3.2$\sigma$. These values differ by about one calibration error, and what separates them is the weight given to six supernovae.

\bibliography{refs_public}{}
\bibliographystyle{aasjournalv7}

\end{document}